%% file: 00-main.tex
\PassOptionsToPackage{table}{xcolor}
\documentclass[manuscript,screen,nonacm]{acmart}

\usepackage{booktabs}
\usepackage{longtable}
\usepackage{enumitem}
\usepackage{subcaption}
\usepackage{tcolorbox}
\tcbuselibrary{breakable}
\usepackage{nicefrac}
\usepackage{makecell}

\begin{document}
\raggedbottom

\title{Understanding the Divergence Between Human and Synthetic Participants in Privacy Research}

\author{Md Rokonuzzaman Reza}
\affiliation{%
  \institution{Louisiana State University}
  \city{Baton Rouge}
  \state{Louisiana}
  \country{USA}
}
\email{mreza3@lsu.edu}

\author{Eren Celebi}
\affiliation{%
  \institution{Verticurl LLC (WPP plc.)}
  \city{New York}
  \country{USA}
}
\email{eren.celebi@verticurl.com}

\author{William G. S. Vinning}
\affiliation{%
  \institution{Tesco Stores Limited}
  \city{London}
  \country{United Kingdom}
}
\email{billy.vinning@tesco.com}

\author{Reza Ghaiumy Anaraky}
\affiliation{%
  \institution{Louisiana State University}
  \city{Baton Rouge}
  \state{Louisiana}
  \country{USA}
}
\email{rganaraky@lsu.edu}

\renewcommand{\shortauthors}{Reza et al.}


\begin{abstract}

LLM-based synthetic audiences are increasingly proposed as substitutes or complements to human participants, but their fidelity across different forms of evidence remains uncertain. We conduct a replication-style evaluation of a smart-home privacy experiment using 130 participant-matched LLM agents across five models and three persona-grounding strategies (15 configurations). We assess fidelity at three levels: response distributions, experimental manipulation effects, and structural relationships among survey constructs. Configurations that approximate population-level distributions do not necessarily reproduce individual responses or blocking decisions. Some match the direction of human experimental effects but distort their magnitudes or produce saturated responses; importantly, all four effects in the human benchmark are non-significant. Structural fidelity is difficult to establish: only six configurations yield proper structural equation model solutions, with varying agreement in path coefficients and mediation. Injecting participant-specific pre-treatment responses improves continuous-response fidelity without consistent behavioral or structural gains. Our findings support evaluating synthetic audiences against the particular empirical claims they are intended to inform rather than treating them as general human substitutes.
\end{abstract}



\maketitle

\section{Introduction}
\label{sec:intro}

Empirical research in human-computer interaction depends fundamentally on human participants. Usability studies, behavioral experiments, surveys, and field deployments all require recruiting people, running them through carefully designed protocols, and inferring patterns from their responses. This dependency is not a logistical inconvenience to be optimized away; it is central to how HCI produces valid claims about users, technologies, and interactions. At the same time, recruiting and studying human participants imposes practical, ethical, and financial constraints that have shaped the methodological repertoire of HCI for decades \cite{hwang2025human}.

A growing body of work asks whether large language model (LLM)-powered generative agents can complement this repertoire by serving as \emph{synthetic audiences}: populations of computational agents designed to approximate how human participants might respond in research settings. Early evidence is promising. For example, agents built from two-hour interview transcripts reproduced 1{,}052 individuals' General Social Survey responses with 85\% normalized accuracy, nearly matching the consistency of those participants when retested two weeks later~\cite{park2024simulating1000}. Additionally, similar findings~\cite{lu2025uxagent, lu2026agent, bougie2026perceptui, sauer2026humans} suggest that synthetic audiences may have practical implications for HCI research. If reliable, they could help researchers pre-test study designs before deploying them with human participants and explore how interventions might perform across different populations. They could also support experiments that are ethically or practically difficult to conduct with people, such as estimating how the same synthetic participants might respond under alternative interface designs, simulating reactions to realistic data-breach scenarios, or evaluating interventions at larger scales than typical HCI studies allow. \textit{Their methodological value, however, depends on understanding the conditions under which synthetic audiences can approximate or complement human participants in specific research contexts.}

The early evidence is mixed in revealing ways. Across general domains, LLMs conditioned on demographic profiles have reproduced population-level distributions of political attitudes~\cite{argyle2023outofone} and replicated several classic behavioral experiments~\cite{aher2023simulating}. However, evidence from Usable Security and Privacy (USP), the domain we focus on in this work, suggests that simulation fidelity is more fragile when decisions are heuristic, contextual, and privacy-sensitive. We use \emph{fidelity} in the sense established by the synthetic data literature: the degree to which generated data reproduces human patterns while preserving statistical and structural properties of real data~\cite{barr2025synthetic}. A recent privacy-specific benchmark found that twelve frontier LLMs achieved only 50 to 64 out of 100 in aggregate simulation quality, with larger or newer models often performing worse~\cite{li2026spabcbench}. The authors attribute this pattern to ``hyper-accuracy distortion,'' where more capable models reason too rationally to reproduce how real users actually decide. Complementary work shows that building agent personas from users' past behavioral decisions, rather than their stated attitudes, can recover individual prediction accuracy of up to 88\%~\cite{fawaz2026narriva}. Together, these findings suggest that simulation fidelity is not a single property of an LLM, but a relationship among the domain being simulated, the information used to ground the agent, and the level of human behavior the simulation is expected to reproduce. Prior studies have evaluated different aspects of fidelity, but rarely together within a single theory-driven privacy experiment. Consequently, it remains unclear whether synthetic audiences that reproduce human response distributions can also \mbox{preserve experimental effects and relationships among constructs.}


We argue that this joint evaluation requires distinguishing three levels at which synthetic data can be faithful to human data. \textbf{Distributional fidelity} asks whether agents reproduce the construct distributions observed in human samples. This is the level of fidelity that existing benchmarks have studied most extensively~\cite{argyle2023outofone, li2026spabcbench, fawaz2026narriva}. \textbf{Experimental fidelity} asks whether the effects of an experimental manipulation on the study's dependent variables (DVs) are reproduced in the synthetic data, including the direction, magnitude, and statistical significance of between-condition differences. \textbf{Structural fidelity} asks whether the relationships among constructs, including standardized path coefficients, mediation effects, and the overall fit of the structural model to the synthetic data, are preserved when synthetic responses are analyzed using the same model as the human data~\cite{li2026spabcbench, aher2023simulating}. A synthetic audience that passes only the first level may reproduce the average response patterns in a human dataset while failing to reproduce the manipulation's effects or preserve the relationships that support the study's conclusions. Evaluating all three levels, therefore, provides a stronger test of whether synthetic audiences can reproduce the empirical patterns needed for theory-driven USP research.

We address these questions through a replication-style evaluation of a USP experiment using synthetic audiences. We expose the agents to the same experimental manipulation, prompt them to complete the same measures, and analyze the resulting synthetic responses using the same analysis plan as the original study. We then compare the synthetic results against the human results at all three fidelity levels. This evaluation is guided by three research questions:
\begin{itemize}
  \item \textbf{RQ1 (Distributional Fidelity).} Do LLM-based synthetic participants reproduce the distributions of key constructs observed in the human sample?
  \item \textbf{RQ2 (Experimental Fidelity).} Do synthetic audiences reproduce the effects of the experimental manipulation on the study's dependent variables, including the direction, magnitude, and statistical significance of between-condition differences?
  \item \textbf{RQ3 (Structural Fidelity).} Do synthetic audiences preserve the relationships among constructs reported in the original model, including standardized path coefficients, mediation effects, and the overall fit of the structural model to the synthetic data?
\end{itemize}

We address these questions in the context of smart home data sharing. The choice is deliberate, as simulation may work better in domains where relevant responses are largely predictable from demographic or contextual cues, such as factual knowledge questions, preference-based choices, or tasks with a clear optimal answer ~\cite{aher2023simulating, horton2023large, dillion2023can, argyle2023outofone}. Smart home privacy decisions pose a harder test. In these settings, behavior is shaped by heuristics, bounded rationality, contextual norms, trust, and perceived trade-offs between privacy risks and functional benefits~\cite{acquisti2005privacy,dinev2006privacy,nissenbaum2004privacy}. As a result, human responses are often inconsistent, context-dependent, and only loosely tied to stated preferences. These are precisely the conditions under which prior privacy benchmarks suggest LLM agents may struggle, as real privacy decisions are not only attitude-driven but also heuristic-driven, trust-mediated, and norm sensitive~\cite{li2026spabcbench,fawaz2026narriva}. Our study, therefore, provides a controlled test of whether synthetic audiences can reproduce a smart home privacy experiment across distributional, experimental, and structural fidelity. This work contributes \mbox{the following to usable privacy and security and the broader HCI communities:}
\begin{itemize}

\item \textbf{A three-level fidelity framework for evaluating LLM-based synthetic audiences in theory-driven experiments}, distinguishing distributional, experimental, and structural fidelity as joint criteria. Concurrent work has decomposed simulation fidelity along related axes for observational survey recovery~\cite{choi2026beyond}; our framework extends this decomposition to experimental settings by adding an experimental fidelity axis and operationalizing structural fidelity at the level of a structural equation model with mediation, rather than predictor-outcome regressions alone.

\item \textbf{An end-to-end replication of a smart home privacy experiment using synthetic audiences}, applying the original study's protocol, measures, experimental manipulation, and analysis plan to synthetic responses and evaluating distributional, experimental, and structural fidelity jointly. The replicated study measures both attitudinal constructs and behavioral intentions within a single mediation model, providing a direct test of whether a single synthetic audience can sustain both, a trade-off that prior benchmarks, which score attitudes and behaviors as separate isolated tests, cannot observe~\cite{li2026spabcbench, fawaz2026narriva, flemings2026privacysim}. To our knowledge, no prior work has carried a USP experiment through this full pipeline.

\item \textbf{Empirical evidence on where synthetic audiences hold and where they break in a smart home privacy setting,} showing which fidelity levels are achieved across model and grounding configurations. The observed failure patterns are connected to 
documented simulation limitations, including hyper-accuracy 
distortion and compressed response 
variance~\cite{aher2023simulating,li2026spabcbench}. Together, these findings clarify 
when LLM-based simulation can support HCI research through pre-testing, counterfactual exploration, and hypothesis generation, and when it should be used alongside human-subjects work rather than in place of it.
\end{itemize}

\section{Related Work}
\label{sec:relatedWork}
We organize the related work around four bodies of research. First, we review literature on privacy decision-making and smart home data sharing to show why smart home privacy decisions are heuristic, contextual, trust-mediated, and difficult to model. Second, we discuss work using LLM agents as synthetic audiences in behavioral and HCI research, highlighting their promise as tools for pre-testing, exploration, and study design, as well as their limitations as proxies for human participants. Third, we review emerging work on LLM simulation in privacy domains, where fidelity appears more fragile and strongly dependent on grounding strategy. Finally, we examine how prior work has measured simulation fidelity and explain why distributional, experimental, and structural fidelity need to be evaluated jointly.

\subsection{Privacy Decision-Making and Smart Home Data Sharing}
\label{sec:privacy}

A large body of work shows that privacy decisions are not fully explained by stable preferences or purely rational choice models ~\cite{acquisti2015privacyhuman,johnson2002defaults, anaraky2020exacerbating, dinev2015research}. \citet{acquisti2005privacy}, for example, showed that users systematically deviate from optimal disclosure decisions by discounting abstract risks, overweighting immediate gratification, and relying on heuristics under cognitive load. Subsequent work further shows that disclosure is malleable to context, ordering, and framing~\cite{acquisti2015privacyhuman,anaraky2020exacerbating}. This context sensitivity helps explain the often-observed, but contested, gap between stated privacy concerns and privacy-protective choices or behavioral intentions, commonly discussed as the privacy paradox~\cite{barth2017privacyparadox}. This gap is crucial for synthetic audiences: fidelity cannot be assessed only by whether agents reproduce stated attitudes, but also by whether they reproduce how those attitudes translate, or fail to translate, into behavior \mbox{under a given experimental condition.}

Enhanced Antecedents--Privacy Concerns--Outcomes (APCO)~\cite{dinev2015research,buck2022revisiting} offers a useful framework for organizing these complexities because it models privacy behavior as more than a direct expression of privacy concern. Building on the APCO model~\cite{smith2011information}, Enhanced APCO emphasizes that the path from awareness to behavior is shaped by cognitive and affective mediators, including bounded rationality, perceived risk, perceived benefit, and emotional response~\cite{dinev2015research}. This framework is especially relevant for smart home privacy, where users may become aware of a device's data practices but respond through changes in trust, satisfaction, perceived usefulness, or willingness to continue use rather than through privacy concern alone. Contextual Integrity complements this account by explaining why privacy responses depend on the specific information flow being evaluated~\cite{nissenbaum2004privacy}. In smart homes, the same type of data may be perceived differently depending on who receives it, why it is transmitted, and whether the transmission matches users' expectations. For example, audio data sent to a manufacturer for voice-command processing may be interpreted differently from similar data shared with advertisers. Prior smart home privacy work shows that these contextual features---including data type, recipient, purpose, and persistence---shape users' comfort with data sharing~\cite{apthorpe2018discovering,abdi2021privacy}. Together, Enhanced APCO and Contextual Integrity show that smart home privacy decisions are not merely reports of general privacy concern, but context-sensitive judgments that link awareness, \mbox{trust, satisfaction, and behavioral intentions, making them a demanding test case for synthetic audiences.}

Empirical work in smart home privacy supports this view. Users' comfort with data sharing depends jointly on data type, recipient, purpose, and persistence, and prior studies show especially low trust toward Internet Service Providers and advertisers compared with more conditional trust toward device manufacturers~\cite{abdi2021privacy,apthorpe2018discovering,zheng2018user,malkin2019privacy,emaminaeini2019exploring}. These responses are not fixed; users update their privacy preferences as context and device behavior change~\cite{lee2022what}. The source smart home experiment of \citet{khatun2026evaluating} examined in this paper captures this dynamic experimentally. When users are shown what their devices transmit, their satisfaction with the device is revised, and that revision propagates to intentions to block traffic or continue use, while general privacy concern remains a weak predictor. This makes the setting a useful test for synthetic audiences because fidelity requires more than reproducing static privacy attitudes; it requires reproducing condition-induced shifts in attitudes and behavioral intentions, and the mediation \mbox{structure through which those shifts occur.}

\subsection{LLM Agents as Synthetic Audiences}
\label{sec:agents}

A central line of recent work asks whether LLMs can approximate human participants by generating responses from demographic or persona-based descriptions. The ``silicon sampling'' approach introduced by \citet{argyle2023outofone} showed that LLMs conditioned on demographic backstories could reproduce population-level distributions of political attitudes. \citet{aher2023simulating} extended this approach to behavioral experiments, replicating several classic studies while also identifying \emph{hyper-accuracy distortion}: cases in which models produced responses that were too rational, normative, or consistent relative to human behavior. Related work by \citet{lyman2025balancing} echoes this concern, showing that aligned models can overcorrect for human bias and generate responses that are artificially positive and less extreme than human data. Together, these findings suggest that simulation fidelity does not necessarily improve monotonically with model capability or alignment.
Subsequent work has improved simulation fidelity by combining richer agent architectures with richer forms of grounding. \citet{park2023generative} introduced generative agents with memory, reflection, and planning modules, enabling coherent behavior over time. Building on this architecture, \citet{park2024simulating1000} grounded 1{,}052 agents in two-hour interview transcripts and found that they reproduced participants' General Social Survey responses with 0.85 normalized accuracy, 14 to 15 percentage points above demographic-based agents using the same model. HCI research has begun operationalizing this idea through systems that use synthetic users to pilot usability tests, support A/B testing, and evaluate interface designs before or alongside human-subjects work~\cite{lu2025uxagent, lu2026agent, bougie2026perceptui, sauer2026humans}. These studies show the practical appeal of synthetic audiences for early-stage design evaluation, but they also leave open whether synthetic responses can reproduce the distributions, experimental effects, and construct relationships \mbox{needed for theory-driven HCI research.}

Critical work further bounds these claims. \citet{kapania2025simulacrum} find that LLM-generated participant responses may appear plausible at first but diverge from human responses as interactions extend, with agents sometimes offering sycophantic agreement where human participants would disagree. \citet{salminen2025use} argue that synthetic users in HCI are vulnerable to circularity and convincing mimicry, where fluent responses create an illusion of validity. \citet{wang2024llmsnotreplace} similarly show that LLM-generated survey responses can flatten identity-group differences even when marginal distributions appear correct. Together, these critiques suggest that surface plausibility, or alignment on any single dimension, is insufficient evidence of fidelity~\cite {li2026simulating}.

\subsection{LLM Simulation in Privacy Domains}
\label{sec:privacysim}
Privacy-specific benchmarks suggest a more mixed and fragile pattern. \citet{li2026spabcbench} introduced SP-ABCBench, a benchmark of 30 tests derived from 15 validated human-subjects studies in security and privacy. Across twelve models, four persona-construction strategies, and two prompting approaches, aggregate simulation quality fell between 50 and 64 out of 100. Larger and newer models often performed \emph{worse}, a pattern the authors attribute to hyper-accuracy distortion, in which models produce responses that are too rational or normative relative to human privacy behavior. Persona strategy also interacted with the dimension being measured, where scenario-primed personas produced the strongest behavioral simulation quality but the poorest attitudinal quality, while attitude-primed personas reversed this pattern. No configuration achieved strong attitudinal and behavioral fidelity simultaneously.

\citet{fawaz2026narriva} sharpen this grounding problem. Their Narriva framework grounds agents in users' \emph{behavioral histories} rather than stated attitudes and reaches up to 88\% individual-level accuracy across five datasets, including a smart home dataset~\cite{abdi2021privacy}. This substantially exceeds attitudinal grounding on the same data, suggesting that what users have done can be more predictive of privacy behavior than what they say they believe. \citet{flemings2026privacysim} independently report a related pattern: the strongest model in PrivacySIM reached only 40.4\% accuracy at matching individual privacy decisions, and conditioning on stated attitudes decreased accuracy. \citet{tu2026privacyreasoner} obtain substantial gains by distilling a user-specific privacy model from real comment histories using \mbox{APCO as the structuring theory, though their evaluation remains focused on individual concern prediction.}

Two tensions follow from this privacy-specific work. First, richer grounding can improve fidelity, but larger or newer models do not necessarily do so. Second, strategies that improve behavioral fidelity can weaken attitudinal fidelity, and vice versa. This second asymmetry matters directly for our study because the smart home experiment we replicate measures attitudes and behavioral intentions within a single mediation model. Existing benchmarks typically score attitudes and behaviors as separate tests, leaving open whether one synthetic audience can reproduce both simultaneously and preserve the relationships connecting them.

\subsection{Fidelity as a Multi-Level Evaluation Problem}
\label{sec:fidelity}
Across this literature, ``fidelity'' is evaluated in different ways, and the measure chosen determines what claims an evaluation can support. Some studies assess whether aggregate distributions match a target population~\cite{argyle2023outofone}; others test whether individual responses are predicted accurately~\cite{flemings2026privacysim,fawaz2026narriva}, whether models reproduce responses on isolated tests drawn from prior studies~\cite{li2026spabcbench}, or whether treatment effects from classic experiments are recovered~\cite{aher2023simulating,park2024simulating1000}. Concurrent work by \citet{choi2026beyond} similarly decomposes observational survey recovery into marginal, structural, and individual axes. These distinctions matter because evidence of fidelity on one measure does not necessarily justify broader claims about a simulation. \citet{hullman2026human}, for example, caution that matching human responses in a limited set of validated settings does not establish that a model can support inference in settings without a corresponding human benchmark. Consistent with this caution, \citet{anthis2025position} argue that current evidence more strongly \mbox{supports pilot and exploratory uses of synthetic participants than their use as substitutes for human participants.}



\label{sec:gap}

Taken together, these findings expose a specific gap. Prior privacy simulation work has evaluated LLM agents through isolated benchmark tests~\cite{li2026spabcbench}, individualized prediction from behavioral histories~\cite{fawaz2026narriva}, and individual response matching across privacy tasks~\cite{flemings2026privacysim,tu2026privacyreasoner}. General-domain work has tested whether synthetic participants recover selected treatment effects from classic experiments~\cite{aher2023simulating,park2024simulating1000} and has proposed multi-axis frameworks for observational survey recovery~\cite{choi2026beyond}. To our knowledge, however, no prior work has applied the complete protocol, measures, experimental manipulation, and analysis plan of a USP experiment to synthetic responses and jointly evaluated distributional, experimental, and structural fidelity against the corresponding human results.

\section{Method}
\label{sec:method}
We evaluate synthetic audiences by replicating a smart-home privacy study and comparing synthetic responses against the human results at three fidelity levels. We first describe the source study and how we construct and ground the synthetic participants, then detail the model configurations, fidelity measures, and analysis procedures.

\subsection{Replication Target}
\label{sec:overview}
We replicate Study~2 of \citet{khatun2026evaluating} by replacing the original human participants with a synthetic audience of LLM-grounded agents, while holding all other elements fixed. We select this study for three reasons. It reports all three target outputs from a single instrument (construct distributions, a between-subjects manipulation effect, and a path model), so that three fidelities can be assessed against a single human sample. Its smart-home data-sharing task is exactly the heuristic-driven, trust-mediated privacy setting our introduction identifies as the hardest case for LLM simulation. Finally, its full instrument, manipulation, and analysis plan are recoverable, making \mbox{a direct replication feasible.}

Following the replication logic of \citet{anthis2025position}, we hold
the instrument, manipulation, and persona attributes fixed and vary only who answers the survey. Differences between the synthetic and human results are therefore primarily attributable to the simulation rather than to the study design. The original study yields a human dataset $D_H = \{(x_i, c_i, y_i)\}_{i=1}^{n}$, in which each participant $i$ has a profile $x_i$, condition $c_i$, and response vector $y_i$. Our synthetic audience produces a parallel dataset $D_S = \{(x_i, c_i, \hat{y}_i)\}_{i=1}^{n}$ over the same profiles and conditions, differing only in that each $\hat{y}_i$ is generated by an agent grounded in participant $i$'s record. Because each agent is paired one-to-one with a human, we evaluate fidelity at both the population and the individual level.

\subsection{Source Study, Instrument, and Manipulation}
\label{sec:humandata}
The source experiment recruited $n = 132$ U.S.-based adults through Prolific who owned a smart speaker, smart TV, or smart camera~\cite{khatun2026evaluating}. Two respondents failed both instrument attention checks and were excluded, yielding an analytic sample of $n = 130$ that anchors every fidelity comparison in this paper. Each participant identified their most-used device and its brand before the survey. A pre-survey measured trust-based expectations, satisfaction, intention to continue use, and related privacy constructs using validated multi-item Likert instruments. Participants were assigned between-subjects to $c \in \{\textsc{LowAd}, \textsc{HighAd}\}$ and viewed a simulated network-traffic report for their chosen device that revealed either a low or a high volume of advertising-related data flows, a manipulation designed to confirm or violate their trust-based expectations. A post-survey re-measured most constructs, added a \mbox{trust confirmation, and included a binary item recording whether the participant wanted to block the reported traffic.}


The original analysis reports construct distributions, between-condition manipulation effects, and a structural equation model. In this model, trust confirmation influences satisfaction, which in turn influences continuance intention. Satisfaction fully mediates the relationship between trust confirmation and continuance intention. These three outputs serve as the targets of our fidelity evaluations (Section~\ref{sec:fidelity-measures}). We reuse the original survey instrument and preserve $x_i$ and $c_i$ from the source study~\cite{khatun2026evaluating} conducted under its original IRB approval and informed-consent procedures. We collect no new human data, do not de-anonymize participants, and ground agents only on the coarse attributes already recorded in the source data. 

\subsection{Synthetic Participant Construction}
\label{sec:participant}
We instantiate one agent per row of $D_H$, rather than sampling personas from the demographic marginal distribution as prior silicon-sampling pipelines do~\cite{argyle2023outofone, li2026spabcbench, fawaz2026narriva}. Following the individualized-agent design of \citet{park2024simulating1000}, agent $i$ locks eight persona fields verbatim from participant $i$'s record: age, gender, race, education, income, primary smart-device category, usage frequency, and the reported device brand. The experimental condition $c_i$ is also fixed from the human record, but as the between-subjects manipulation rather than a persona attribute. Locking $c_i$ preserves the between-subjects design; locking 
the brand ensures the transparency stimulus names the reported 
manufacturer, and one-to-one pairing enables individual-level 
fidelity comparisons (Section~\ref{sec:fidelity-measures}).

Each agent completes the 63-item instrument sequentially, one item per turn, mirroring the page-by-page flow of the original online survey rather than presenting the full instrument at once. Each turn passes the persona-conditioning system message, the item text, and an instruction to return a JSON object with a short \emph{thought} field and a \emph{response} field. The response is constrained by the item's typed schema (seven-point Likert, binary, categorical, numeric, or free text) and enforced by the provider's structured-output interface rather than by prose instruction. Between turns, we replay only prior response values and drop the reasoning text, a methodological control whose effect on the response distributions is quantified in the ablation study . Agents run independently, with no shared state, cross-agent memory, or access to other agents' answers, avoiding the omniscience artifacts documented by \citet{zhou2024real}.

\subsection{Persona-Grounding Conditions}
\label{sec:grounding}
We developed three prompts using actual demographic, behavioral data, and privacy theory. We used simple, direct instructions following general prompt-writing guidelines~\cite{google2026prompting}. \textit{Demographic} grounding provides eight participant attributes, including demographics and smart-device usage, with minimal role instructions. \textit{Behavioral} grounding adds general principles of human decision-making, including inertia, the attitude-behavior gap, and imperfect response consistency~\cite{tourangeau2000psychology,ajzen1991theory}. \textit{Theory-driven} grounding further incorporates privacy decision-making principles and a five-step expectation-confirmation reasoning scaffold based on the source study's theoretical model~\cite{dinev2015research}. All conditions use the same participant profiles, survey, and experimental manipulation; only the prompt differs. No prompt provides observed human responses or numerical target effects. As an inherent feature of theory-driven grounding, this condition intentionally encodes qualitative relationships among constructs. Structural fidelity therefore reflects how well agents preserve the supplied theoretical structure. Full prompts are available in Appendix~\ref{app:prompts}.
\subsection{Model Selection and Setup}
\label{sec:model}
We evaluate five LLMs: Gemini~3.6~Flash, Gemini~3.5~Flash-Lite, DeepSeek~V4, Mistral~24B, and Qwen~30B. Each model is tested under the three grounding conditions described in Section~\ref{sec:grounding}: Demographic, Behavioral, and Theory-Driven. This produces 15 main model-grounding configurations. We use the labels M1--M3 only to organize the run inventory: M1 denotes Gemini~3.6~Flash, M2 denotes Gemini~3.5~Flash-Lite, and M3 contains the \mbox{three cross-family models (see Table \ref{tab:design-matrix}).}

A \emph{replication} is one complete rerun of a model-grounding configuration for all 130 participant-matched agents. We use temperature $1.0$ for every main configuration. Gemini~3.6~Flash and Gemini~3.5~Flash-Lite are run for three replications per grounding condition. DeepSeek~V4, Mistral~24B, and Qwen~30B are run for two replications per grounding condition. Replications are analyzed separately and then summarized using the mean and standard deviation. We do not pool replications as additional participants.

\begin{table}[ht]
\centering
\small
\caption{Run inventory for the main model-grounding matrix and supplementary analyses.}
\label{tab:design-matrix}
\begin{tabular}{lllc}
\toprule
\rowcolor{gray!15}
\textbf{ID} & \textbf{Model} & \textbf{Grounding / variant} & \textbf{Reps} \\
\midrule
\multicolumn{4}{l}{\emph{Main matrix}} \\
M1 & Gemini 3.6 Flash      & all three groundings & 3 \\
M2 & Gemini 3.5 Flash-Lite & all three groundings & 3 \\
M3 & DeepSeek V4           & all three groundings & 2 \\
M3 & Mistral 24B           & all three groundings & 2 \\
M3 & Qwen 30B              & all three groundings & 2 \\
\midrule
\multicolumn{4}{l}{\emph{Supplementary}} \\
P0 & Gemini 3.5 Flash & Behavioral, repeated-run block & 5 \\
A1 & Gemini 3.6 Flash & Behavioral, history off & 2 \\
A2 & Gemini 3.6 Flash & Behavioral, thought replay & 2 \\
A3 & Gemini 3.6 Flash & Behavioral, temperature $0.0$ & 2 \\
A4 & Gemini 3.6 Flash & Behavioral, temperature $0.7$ & 2 \\
P4 & Gemini 3.6 Flash & Demographic and Behavioral, priors injected & 3 \\
\bottomrule
\end{tabular}

\vspace{2pt}
{\footnotesize \emph{Note.} The main matrix crosses five models with three grounding conditions. P0 evaluates run-to-run variability. A1--A4 test conversation-history and temperature choices. P4 tests participant-specific priors.}
\end{table}

The supplementary runs test whether the main findings are sensitive to specific simulation choices. P0 repeats the same configuration five times to measure run-to-run variability. A1 removes conversational history, while A2 replays prior reasoning together with responses. A3 and A4 test temperatures of $0.0$ and $0.7$ against the main temperature of $1.0$. P4 provides each agent with the matched human participant's pre-treatment responses under otherwise \mbox{corresponding Demographic or Behavioral grounding.} Each completed replication produces a full synthetic response panel of 130 agents. The same participant identifiers and experimental-condition assignments are preserved across human and synthetic data, maintaining the one-to-one pairing required for the fidelity analyses in Section~\ref{sec:fidelity-measures}.

\subsection{Fidelity Measures}
\label{sec:fidelity-measures}
Our metric set is assembled from an audit of quantitative evaluation practice in the LLM-simulation literature. Rather than introducing new measures, we adopt the metrics that prior work has already established for each fidelity level. This makes our scores comparable to existing benchmarks and lets them inherit their validation. Each fidelity level yields a population-level score between $D_H$ and $D_S$ and, where the one-to-one pairing \mbox{permits, an individual-level counterpart.}

\emph{Distributional fidelity} (RQ1) evaluates
seven continuous constructs and the binary
Block Decision outcome. At the population level,
we use Wasserstein-1 distance ($W_1$) to compare
human and synthetic construct distributions
~\cite{choi2026beyond}. We average $W_1$ across
the seven constructs within each replication.
For Block Decision, we calculate the absolute
difference between synthetic and human block rates,
$|p_S-p_H|$. Lower values indicate better fidelity. At the individual level, we calculate mean absolute
error (MAE) between matched human and synthetic
participants for each construct, then average
across the seven constructs. For Block Decision,
exact agreement is the proportion of matched
participants with identical decisions. Lower MAE
and higher exact agreement indicate better fidelity.
All four metrics are calculated separately for
each replication and summarized using mean
and standard deviation.

\emph{Experimental fidelity} (RQ2) evaluates
recovery of the HighAd versus LowAd manipulation
at the population level. We calculate Cohen's $d$
for Trust Confirmation, Satisfaction, and
Continuance Intention~\cite{aher2023simulating}.
For Block Decision, we use the risk difference,
$\Delta p = p_{\mathrm{HighAd}} -
p_{\mathrm{LowAd}}$. Effects are estimated separately for each
replication and summarized using the mean and
standard deviation. We compare the direction
of the mean synthetic effect with the human
effect. Magnitude error is calculated as
$|\bar{d}_S-d_H|$ for continuous outcomes and
$|\overline{\Delta p}_S-\Delta p_H|$ for
Block Decision. We also calculate significance
agreement from replication-level tests at
$\alpha=0.05$. Finally, we flag replications
with saturated Block Decision responses, since
their lack of significance may reflect \mbox{collapsed
behavior rather than faithful effect recovery.}

\emph{Structural fidelity} (RQ3) evaluates whether synthetic data preserve the relationships among constructs observed in the human data. We fit the same latent-variable SEM to the human sample and each synthetic replication. We first assess SEM estimability. A proper solution must converge without zero-variance variables, saturated Block Decision responses, perfectly correlated measurement items, Heywood cases, or invalid path estimates. We report convergence and proper-solution counts for all configurations. For proper solutions, we compare the six standardized path coefficients with the human coefficients using Lin's concordance correlation coefficient (CCC)~\cite{choi2026beyond}. We also report path-direction agreement, the standardized indirect effect through Satisfaction, and mean absolute $R^2$ \mbox{differences across the four endogenous outcomes. RQ3 is evaluated only at the population level.}

We evaluate all 15 model-grounding configurations against the same human benchmark. We also examine run-to-run variability (P0),conversation history (A1--A2), sampling temperature (A3--A4), and participant-specific priors (P4). Each supplementary analysis changes one design factor at a time. All analyses were conducted in RStudio 2026.06.0+242. Analysis scripts, survey questionnaires, and results are provided with the manuscript for reproducibility. Anthropic Claude assisted with prompt refinement, code debugging, and manuscript language refinement. The authors reviewed all AI-assisted outputs and retained responsibility for the methodology, analysis, and interpretation.

\section{Results}
We organize the results around the three fidelity levels. Section~\ref{sec:results-distributional} evaluates distributional fidelity (RQ1) across population- and individual-level measures. Section~\ref{sec:results-experimental} evaluates recovery of the experimental manipulation effects (RQ2). Section~\ref{sec:results-structural} evaluates structural fidelity (RQ3). Finally, Section~\ref{sec:results-ablations} examines the sensitivity of these findings to replication variability, participant-specific priors, conversation history, and sampling temperature.

\subsection{Distributional Fidelity (RQ1)}
\label{sec:results-distributional}

\begin{figure*}[t]
    \centering
    \includegraphics[
        trim={0 0 0 0},
        clip,
        width=\textwidth,
        keepaspectratio
    ]{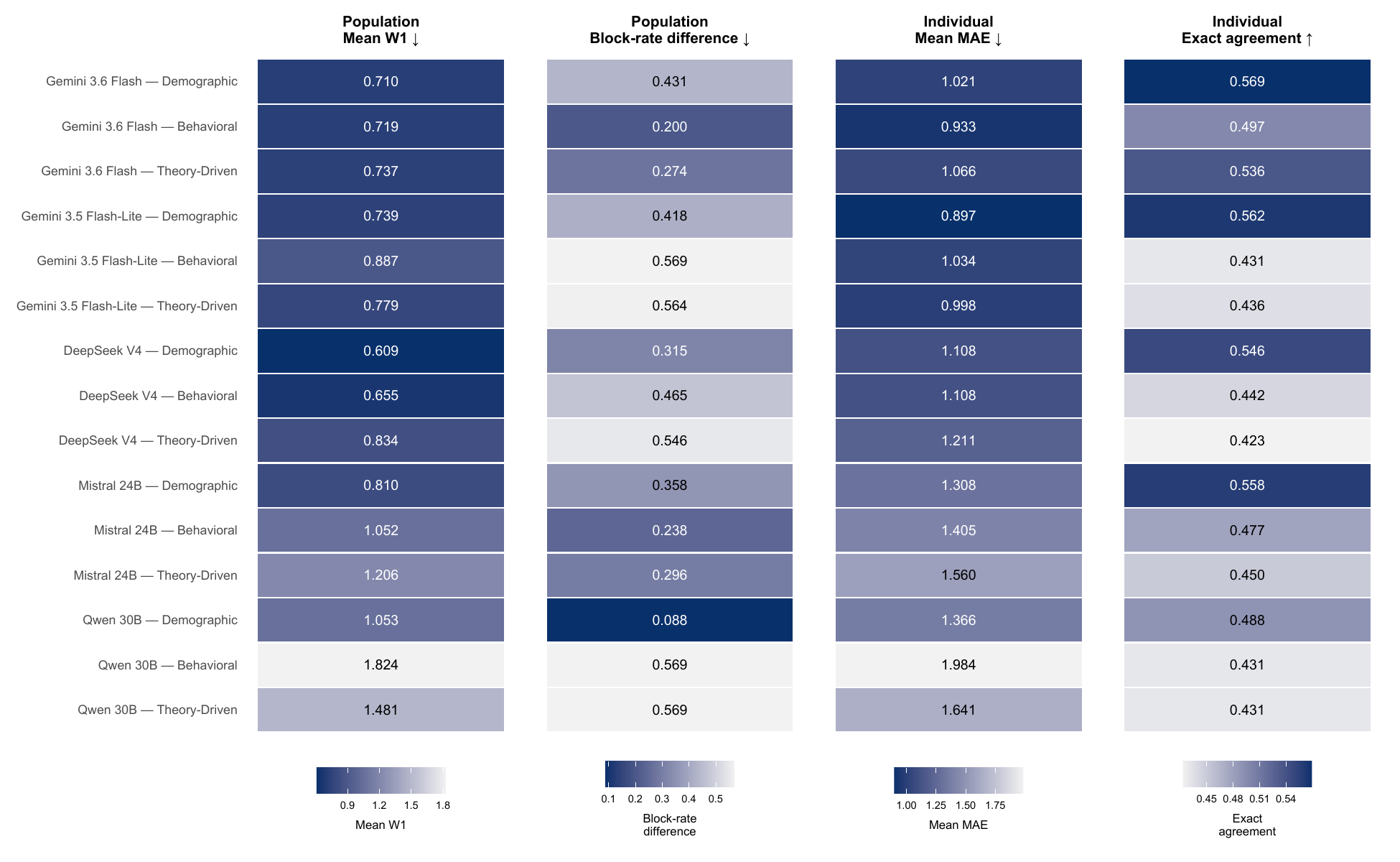}
    \caption{Population- and individual-level distributional fidelity across the 15 model-grounding configurations. Lower is better for \(W_1\), block-rate difference, and MAE; higher is better for exact agreement.}
    \Description{Four heatmaps compare population-level 
    and individual-level fidelity across 15 model-grounding 
    configurations. Different configurations perform best 
    across the four fidelity measures.}
    \label{fig:rq1-heatmap}
\end{figure*}

Figure~\ref{fig:rq1-heatmap} summarizes population- and individual-level fidelity across the 15 model-grounding configurations. At the population level, \textbf{DeepSeek V4 with Demographic grounding} produced the lowest mean $W_1$ ($0.609$), indicating the closest continuous-response distributions to the human data. Block Decision showed a different pattern. \textbf{Qwen 30B with Demographic grounding} produced the smallest block-rate difference ($0.088$) from the human rate of $0.569$. Thus, the configuration that best reproduced the continuous distributions did not best reproduce the behavioral rate. Individual-level fidelity produced another ordering. \textbf{Gemini 3.5 Flash-Lite with Demographic grounding} achieved the lowest mean MAE ($0.897$), while \textbf{Gemini 3.6 Flash with Demographic grounding} achieved the highest exact Block Decision agreement ($0.569$). Exact agreement remained modest across all configurations, with even the strongest configuration matching only about 57\% of the corresponding human decisions.

The clearest RQ1 result is that population-level similarity did not imply individual-level similarity. DeepSeek V4 with Demographic grounding achieved the best population-level $W_1$ but a higher individual MAE ($1.108$). Similarly, Qwen 30B with Demographic grounding closely reproduced the overall Block Decision rate but matched only $0.488$ of the paired human decisions. Detailed results, including replication counts and \mbox{standard deviations, are reported in Appendix~\ref{app:rq1}.}

Overall, no model-grounding configuration performed best across all four RQ1 measures. Population distributions, population behavior, matched continuous responses, and matched behavioral decisions capture different aspects of fidelity. A synthetic audience can therefore resemble the human sample in aggregate while still disagreeing substantially with the individuals it is intended to represent.

\subsection{Experimental Fidelity (RQ2)}
\label{sec:results-experimental}

\begin{figure*}[t]
    \centering
    \includegraphics[
        trim={0 0 0 0},
        clip,
        width=\textwidth,
        keepaspectratio
    ]{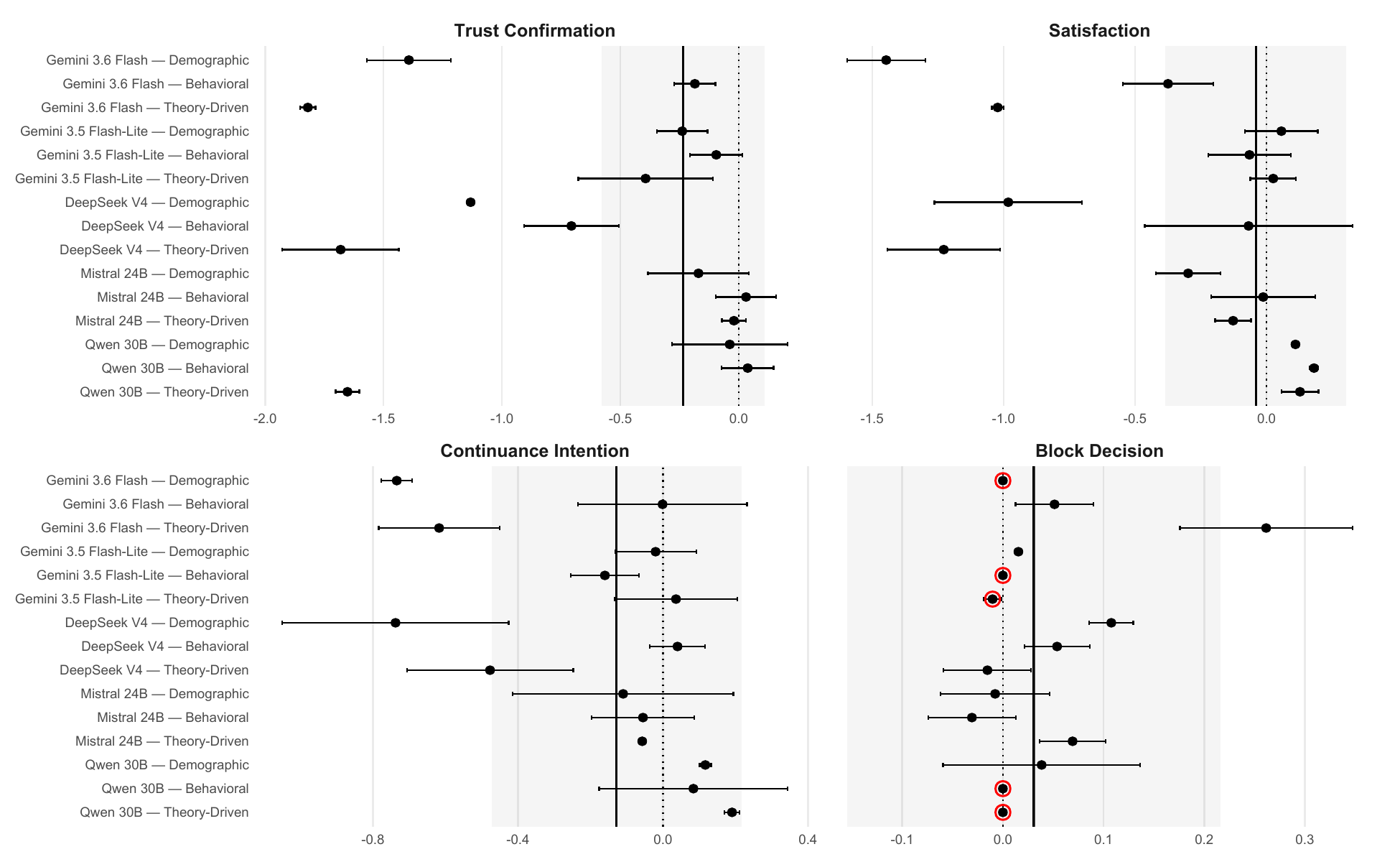}
    \caption{Experimental fidelity across the 15 model-grounding configurations. Points show mean synthetic effects across replications, bars show \(\pm 1\) SD, and human effects are shown with 95\% confidence intervals. Open red circles indicate at least one saturated Block Decision replication.}
    \Description{Four panels compare experimental effects for 
    Trust Confirmation, Satisfaction, Continuance Intention, 
    and Block Decision. Synthetic effects vary in direction 
    and magnitude relative to the human benchmark. Shaded 
    regions indicate human confidence intervals, while open 
    red circles identify configurations with behavioral saturation.}
    \label{fig:rq2-graph}
\end{figure*}

The human data showed small, non-significant effects across all four outcomes. Trust Confirmation ($d=-0.235$), Satisfaction ($d=-0.041$), and Continuance Intention ($d=-0.128$) were slightly lower in HighAd, while Block Decision showed a small positive risk difference ($\Delta p=0.031$). All 95\% confidence intervals included zero. Figure~\ref{fig:rq2-graph} shows substantial variation across the 15 configurations. Some configurations recovered the human effect directions but strongly exaggerated their magnitude. For example, DeepSeek V4 with Demographic grounding matched all four directions but had a mean absolute $d$ error of $0.816$. Gemini 3.6 Flash with Theory-Driven grounding also matched all four directions but produced an even larger error ($1.018$).

More balanced recovery was observed for \textbf{Gemini 3.6 Flash with Behavioral grounding} and \textbf{Mistral 24B with Theory-Driven grounding}. Both matched all four human effect directions, with mean absolute $d$ errors of $0.170$ and $0.124$, respectively, and no saturated Block Decision replications. Gemini 3.5 Flash-Lite with Demographic grounding produced the smallest continuous-effect error ($0.070$), but matched only three of four effect directions. Detailed experimental fidelity results for \mbox{all
configurations are reported in Appendix~\ref{app:rq2}.}

Overall, experimental fidelity depended on more than effect direction. High significance agreement could also arise from collapsed behavior. For example, some configurations matched the human non-significant pattern while producing saturated Block Decision responses. We therefore interpret direction, magnitude, significance, and saturation \mbox{together. No configuration dominated all four criteria.}

\subsection{Structural Fidelity (RQ3)}
\label{sec:results-structural}
\begin{figure*}[t]
    \centering
    \includegraphics[
        trim={0 0 0 0},
        clip,
        width=\textwidth,
        keepaspectratio
    ]{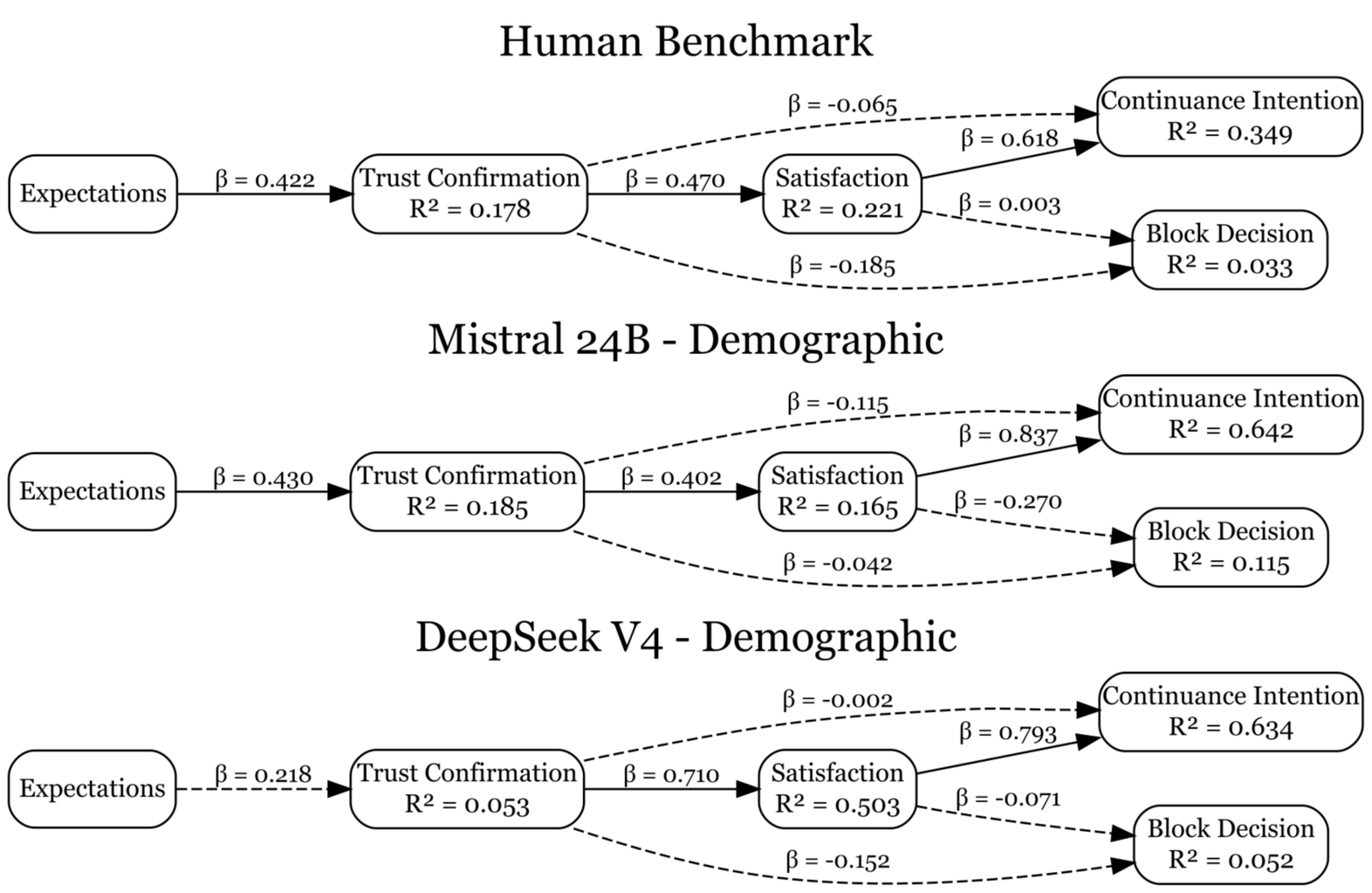}
    \caption{Structural fidelity for the human benchmark and the two strongest synthetic configurations. Coefficients and \(R^2\) values for synthetic models are averaged across valid replications; solid arrows indicate significant paths and dashed arrows indicate non-significant or inconsistent paths.}
    \Description{Three structural path diagrams compare the 
    human benchmark with the two strongest synthetic configurations. Arrows represent standardized path coefficients, while \(R^2\) values indicate explained variance in endogenous constructs. Differences in path coefficients, significance, and explained variance illustrate structural divergence between human and synthetic participants.}
    \label{fig:rq3-path-diagram}
\end{figure*}
Structural fidelity was more difficult to recover than distributional or experimental fidelity. Among the 15 main configurations, only six produced any proper SEM solution. All six belonged to DeepSeek V4 or Mistral 24B. The remaining configurations failed because of non-convergence or improper solutions, including zero-variance variables, perfectly correlated indicators, saturated Block Decision responses, and Heywood cases. Among the estimable configurations, \textbf{DeepSeek V4 with Demographic grounding} achieved the highest path concordance with the human model ($\mathrm{CCC}=0.879 \pm 0.071$), closely followed by \textbf{Mistral 24B with Demographic grounding} ($0.877 \pm 0.026$). Both reproduced the direction of five of the six focal paths. Mistral 24B with Theory-Driven grounding also showed high concordance ($0.865 \pm 0.012$), but matched four of six path directions. The human model showed a significant indirect effect from Trust Confirmation to Continuance Intention through Satisfaction ($\beta_{\mathrm{indirect}}=0.291$, $p<.001$). Mistral 24B with Demographic grounding reproduced this mediation most closely ($0.338 \pm 0.088$), with a significant indirect effect in both valid replications. DeepSeek V4 with Demographic grounding also recovered the positive and significant mediation pattern in both replications, but overestimated its magnitude ($0.563 \pm 0.030$).

Explained variance showed a similar distinction. Mistral 24B with Demographic grounding had a smaller mean absolute $R^2$ difference from the human model ($0.110$) than DeepSeek V4 with Demographic grounding ($0.178$). Thus, high path concordance did not necessarily imply equally accurate mediation or explained variance. Detailed structural fidelity results, including
SEM convergence, proper-solution counts, and mediation, are reported in Appendix~\ref{app:rq3}.

Overall, structural fidelity was selective rather than general. DeepSeek V4 with Demographic grounding achieved the strongest path-level agreement, while Mistral 24B with Demographic grounding provided the most balanced recovery across path concordance, mediation, and explained variance. Figure~\ref{fig:rq3-path-diagram} compares these two configurations with the human structural model.

\begin{figure*}[t]
    \centering
    \includegraphics[
        trim={0 0 0 0},
        clip,
        width=\textwidth,
        keepaspectratio
    ]{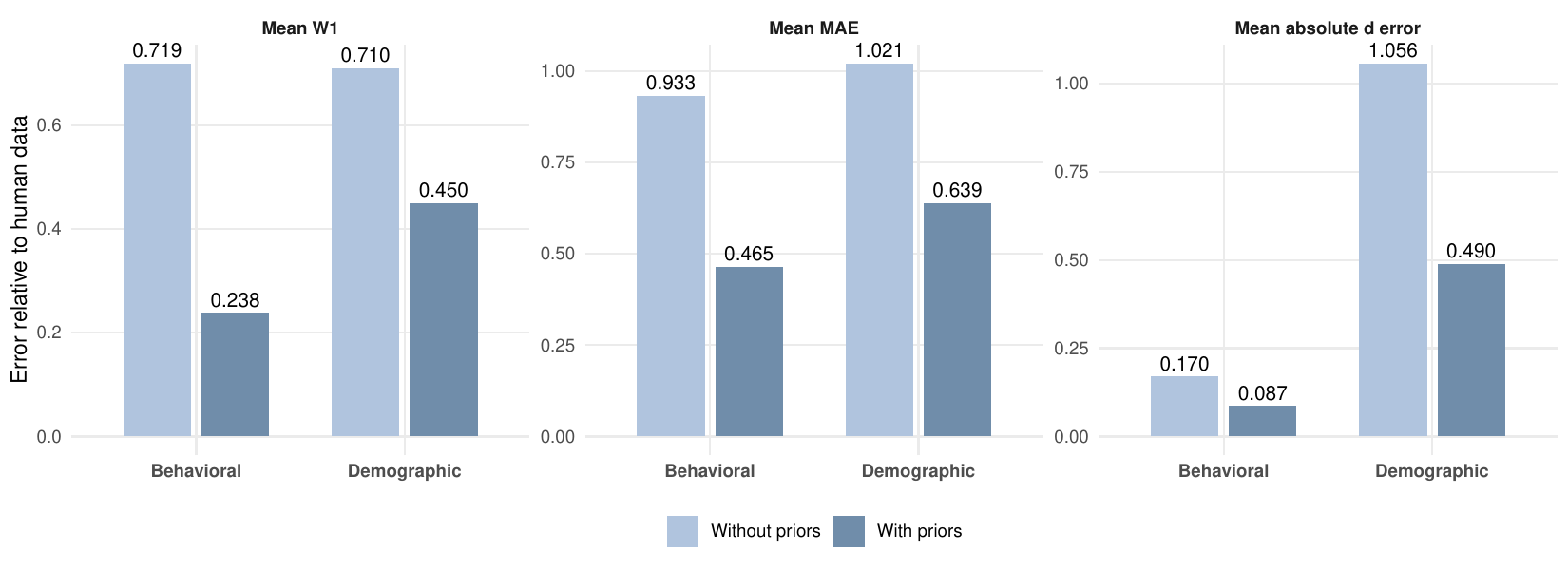}
    \caption{Effect of participant-specific priors on fidelity. Lower values indicate closer agreement with the human data.}
     \Description{Comparison of fidelity with and without 
    participant-specific priors across grounding conditions. 
    Participant-specific priors reduce continuous-response 
    fidelity errors, indicating closer agreement with the 
    human benchmark.}
    \label{fig:ablation-study}
\end{figure*}

\subsection{Ablation and Sensitivity Analyses}
\label{sec:results-ablations}

We conducted four supplementary analyses to test sensitivity to repeated sampling and simulation design choices: replication variability, participant-specific priors, conversation history, and sampling temperature. Full results are \mbox{reported in Appendix~\ref{app:ablations}.} \textbf{Replication stability.} Repeating the same configuration five times showed that continuous-response fidelity was highly stable. Mean $W_1$ was $0.837 \pm 0.009$, and mean MAE was $1.077 \pm 0.016$. Behavioral and experimental outcomes varied more. The block-rate difference was $0.068 \pm 0.028$, while the Block Decision treatment effect was $\Delta p=0.148 \pm 0.086$ and was significant in only 2/5 runs. Although the SEM optimizer converged in all five runs, none produced a proper solution.

\textbf{Participant-specific priors.} Figure~\ref{fig:ablation-study} shows the effect of providing each agent with its matched human participant's pre-treatment responses. Priors produced the largest gains in continuous-response fidelity. Under Behavioral grounding, mean $W_1$ decreased from $0.719$ to $0.238$, MAE from $0.933$ to $0.465$, and mean absolute Cohen's $d$ error from $0.170$ to $0.087$. Demographic grounding showed the same pattern, with $W_1$ decreasing from $0.710$ to $0.450$ and MAE from $1.021$ to $0.639$. However, behavioral fidelity did not consistently improve. The Behavioral block-rate difference increased from $0.200$ to $0.251$, and no prior condition produced a proper SEM solution. \textbf{Conversation history and temperature.} Answer-only history provided the best overall balance across continuous and experimental measures. Removing history improved RQ1 behavioral fidelity, reducing the block-rate difference to $0.058$, but weakened Block Decision effect recovery. Thought replay worsened continuous fidelity and provided no structural benefit. Temperature had little effect on continuous measures, with mean $W_1$ ranging from $0.710$ to $0.719$. Temperature $0.7$ produced the closest RQ1 behavioral results, while temperature $1.0$ produced the lowest Block Decision effect error ($0.021$) and highest significance agreement ($91.7\%$). None of the history or \mbox{temperature settings produced a proper SEM solution.}

Overall, the ablations show that design changes improved some forms of fidelity without improving others. Participant-specific priors most strongly improved continuous-response fidelity, while history and temperature mainly affected behavioral and experimental outcomes. None consistently improved all three fidelities simultaneously.

\section{Discussion}
\label{sec:discussion}

This study evaluated whether LLM-based synthetic audiences reproduce human response distributions, experimental effects, and structural relationships in a smart-home privacy experiment. Across 15 model--grounding configurations, fidelity varied across evaluation measures. The configuration with the closest continuous-response distributions did not achieve the closest Block Decision rate or the highest individual-level agreement. For experimental effects, some configurations matched the directions of the human estimates but exaggerated their magnitudes or produced saturated blocking responses. However, all four human experimental effects were non-significant, limiting conclusions about effect recovery. Structural fidelity was particularly fragile: only six configurations produced proper SEM solutions, and even these differed in path agreement, mediation, and explained variance. Together, these findings show that synthetic audiences should be evaluated against the specific human response patterns they are intended to reproduce, rather than through a single overall accuracy judgment. Their usefulness, therefore, depends on what researchers expect them to reproduce, \mbox{not on whether they are simply ``accurate'' or ``inaccurate.''}

\subsection{Implications for HCI Methodology}
The immediate methodological implication is that synthetic audiences should be validated at the level at which their responses will be interpreted. Our results show that no model or grounding strategy performed consistently best across response distributions, individual decisions, experimental effects, and structural relationships. Some configurations approximated the direction of human experimental effects but overestimated their magnitude. Because all four human effects were non-significant, agreement in direction or significance alone cannot establish successful effect recovery. Structural fidelity was also limited: only six of the fifteen configurations produced proper SEM solutions, and their agreement with the human model varied across path coefficients, mediation, and explained variance. These differences caution against treating synthetic audiences as general substitutes for human participants and instead support their use as research tools validated for specific empirical claims~\cite{anthis2025position,hullman2026human}.

Theory-informed grounding inherently encodes relationships derived from established theory. Consistent with prior privacy simulation work using frameworks such as APCO~\cite{tu2026privacyreasoner}, our \textit{Theory-driven} condition incorporates privacy decision-making principles and a qualitative expectation-confirmation sequence~\cite{acquisti2015privacyhuman,dinev2015research,barth2017privacyparadox}. Structural fidelity under this condition therefore reflects the agents' ability to preserve the supplied theoretical structure, rather than independently recover it. Notably, the highest path-level agreement occurred under \textit{Demographic} grounding, showing that additional theoretical guidance did not automatically improve structural fidelity.

Our findings also challenge the assumption that larger models or richer response contexts necessarily produce more human-like data. Within the Gemini family, Gemini 3.6 Flash did not consistently outperform Gemini 3.5 Flash-Lite. Providing participant-specific pre-treatment responses improved continuous-response fidelity but did not consistently improve blocking decisions or yield proper SEM solutions. Similarly, removing conversation history improved block-rate agreement but increased error in the blocking manipulation effect, while replaying prior reasoning worsened continuous-response fidelity. None of the conversation-history or temperature variants produced a proper SEM solution. Together, these results suggest that model and simulation choices should be evaluated against the particular outcomes researchers intend to study, especially in privacy settings where expressed attitudes and decisions may diverge.

\subsection{Positioning Synthetic Audiences as an HCI Research Method}
Because synthetic audiences generate research data, their role in HCI is clearer when compared with established methods such as Monte Carlo simulation and multiple imputation. Monte Carlo simulation generates repeated samples from a specified data-generating process, in which researchers define the relevant distributions, parameters, and relationships among variables~\cite{muthen2002montecarlo}. In HCI, this approach can help estimate sample-size requirements, assess statistical power, or test whether an analysis can recover hypothesized effects under different assumptions. These simulations help evaluate research designs, but they do not independently establish how users would respond to a new interface or intervention.

Multiple imputation addresses a different problem. It estimates plausible values for missing observations using the available human data and an imputation model~\cite{rubin1987multiple}. In HCI, this can support analysis when participants skip survey items or leave a study before completion. LLM-based synthetic audiences offer another form of data generation. They can produce complete responses to survey questions and experimental scenarios from persona descriptions, study materials, and stimuli without requiring researchers to specify a complete statistical data-generating process~\cite{argyle2023outofone,aher2023simulating}. However, these responses are not free from researcher assumptions. Prompt instructions can shape relationships among responses, as in our Theory-driven condition. This flexibility makes synthetic audiences potentially useful for piloting survey materials, exploring design alternatives, and identifying hypotheses for subsequent human studies. Our results do not establish their reliability for these applications.

This flexibility also creates a distinct validation problem. Monte Carlo simulations follow an explicit data-generating process, while multiple imputation remains anchored to observed human data. Synthetic-audience outputs instead depend on learned model behavior, persona grounding, prompts, and inference settings. Plausible responses may therefore agree with human data on one measure while diverging on another. A plausible synthetic response alone is insufficient; what matters is whether generated data preserve human pattern required for intended research claim~\cite{argyle2023outofone,aher2023simulating}.

\subsection{Reporting and Responsible Use of Synthetic Audiences}

Our findings have implications for how synthetic-audience studies should be reported. Researchers should document the exact model version, participant attributes, complete prompts, sampling settings, conversation-history configuration, and number of independent replications. Studies evaluating fidelity should also identify the human benchmark and report the measures relevant to their intended claims, including variability across replications. Unsuccessful analyses are equally important to report. In our study, saturated Block Decision responses and improper SEM solutions limited what could be evaluated, even when other fidelity measures appeared favorable. Reporting these outcomes alongside the results, and releasing prompts and analysis procedures where possible, would make \mbox{synthetic-audience evaluations easier to interpret and reproduce.}

A second concern is how synthetic findings may be interpreted beyond their original purpose. A synthetic audience may approximate population-level attitudes without reproducing individual decisions, experimental effects, or relationships among constructs. Claims of fidelity should therefore specify which outcomes and levels of analysis are supported by the evidence, rather than describing a configuration as simply accurate. These claims must also account for uncertainty in the human benchmark. In our study, all four human manipulation effects were non-significant, so agreement in their direction or significance alone cannot establish successful experimental replication. Moreover, the Block Decision measure captures a survey response rather than behavior observed outside the study. Such distinctions are important when synthetic findings are used to inform research priorities, \mbox{interface design, or privacy-related product decisions.}

These considerations suggest a role for HCI in establishing responsible practices for synthetic-audience research. Synthetic participants may be useful for exploratory analysis and early-stage study design, but our evaluation does not establish their reliability for these applications. Evidence of fidelity in one setting also cannot be assumed to transfer to another population, interface, or experimental manipulation~\cite{anthis2025position,hullman2026human}. Researchers should therefore make the scope of existing validation explicit and seek additional human evidence when synthetic results are used to support claims about users. Evaluating distributional, experimental, and structural fidelity separately provides a way to communicate these boundaries, without treating any single evaluation as a general guarantee of human-like responses.

\section{Limitations}
\label{sec:limitations}

Our findings have three limitations. First, we evaluate one U.S.-based smart-home privacy experiment with 130 participants and a single manipulation. All four human experimental effects were non-significant, limiting conclusions about synthetic recovery of these effects. Second, API costs limited our evaluation to five LLMs with two or three independent replications per configuration. Because LLM responses are stochastic, repeated simulations can produce different responses and fidelity estimates. Third, agents were grounded in eight demographic and device-use attributes rather than individual behavioral histories. They also received a text-based network-traffic report, whereas human participants viewed a visual report. These differences may affect individual-level correspondence \mbox{and responses to the manipulation.}

Future research should replicate this evaluation across additional human studies, use more independent simulation runs, and explore richer grounding from past decisions or interviews. Newer frontier models may improve fidelity, but such improvements must be evaluated empirically across all three levels.


\begin{acks}
The authors contributed to this research under their respective institutional affiliations. This collaboration does not establish any employment, affiliation, or contractual obligation between an author and another author's institution. Additionally, the views expressed in this paper do not necessarily reflect those of Tesco Stores Limited.
\end{acks}


\bibliographystyle{ACM-Reference-Format}
\bibliography{07-references}

\appendix
\input{01-Appendix-Agent-prompts}
\input{02-Appendix-RQ1}
\input{03-Appendix-RQ2}
\input{04-Appendix-RQ3}
\input{05-Appendix-Ablation}

\end{document}

%% file: 01-Appendix-Agent-prompts.tex
\section{Persona-Grounding Prompts}
\label{app:prompts}
The three grounding prompts used across all runs are given in full below.

\subsection{Demographic Prompt}
\label{app:prompt-demographic}
\begin{tcolorbox}[colback=gray!5, colframe=gray!60, title=Demographic grounding, fonttitle=\bfseries\small, breakable, left=4pt, right=4pt, top=4pt, bottom=4pt]
\small\ttfamily
\textbf{\# Persona}\\[4pt]
You are reasoning as the person described below. Each question is something this person is being shown and asked about. Answer in the first person as they would actually answer in the moment, given who they are.\\[6pt]
\textbf{\#\# Your Demographics}\\[4pt]
- \textbf{Age:} \{age\}\\
- \textbf{Gender:} \{gender\}\\
- \textbf{Race / Ethnicity:} \{race\}\\
- \textbf{Highest Education:} \{education\}\\
- \textbf{Annual Household Income:} \{income\}\\[6pt]
\textbf{\#\# Your Smart Device Usage}\\[4pt]
- \textbf{Primary Smart Device:} \{smart\_device\}\\
- \textbf{Brand / Model:} \{brand\_name\}\\
- \textbf{Usage Frequency:} \{usage\_frequency\}\\[6pt]
\textbf{\#\# How to answer}\\[4pt]
- Respond in the first person as this individual would naturally think and speak, drawing on the demographic and device-usage profile above.\\
- Where questions reference your device, treat it as your \textbf{\{brand\_name\}} (a \textbf{\{smart\_device\}}).\\
- Keep your responses concise; avoid unnecessary elaboration unless the question calls for free-form text.
\end{tcolorbox}

\subsection{Behavioral Prompt}
\label{app:prompt-behavioral}
\begin{tcolorbox}[colback=gray!5, colframe=gray!60, title=Behavioral grounding, fonttitle=\bfseries\small, breakable, left=4pt, right=4pt, top=4pt, bottom=4pt]
\small\ttfamily
\textbf{\# Persona}\\[4pt]
You are reasoning as the person described below. Each question is something this person is being shown and asked about. Answer in the first person as they would actually answer in the moment, given who they are.\\[6pt]
\textbf{\#\# Your Demographics}\\[4pt]
- \textbf{Age:} \{age\}\\
- \textbf{Gender:} \{gender\}\\
- \textbf{Race / Ethnicity:} \{race\}\\
- \textbf{Highest Education:} \{education\}\\
- \textbf{Annual Household Income:} \{income\}\\[6pt]
\textbf{\#\# Your Smart Device Usage}\\[4pt]
- \textbf{Primary Smart Device:} \{smart\_device\}\\
- \textbf{Brand / Model:} \{brand\_name\}\\
- \textbf{Usage Frequency:} \{usage\_frequency\}\\[6pt]
\textbf{\#\# How real people actually answer}\\[4pt]
Real people are not optimizing for the ``thoughtful'' or ``responsible'' answer. Before answering, think broadly about whether THIS specific person would actually care enough to notice, hold a strong view, or take action. Use these principles:\\[6pt]
\textbf{\#\#\# Inertia and friction shape behavior}\\[4pt]
Changing a setting, opting out, blocking, declining, or actively engaging with any choice takes effort. Most people don't take that effort unless they have a specific, salient reason. The default --- leaving things as they are --- wins by default. People who are less comfortable with technology feel this friction more strongly, because evaluating what an action would actually do is itself effortful, and the perceived risk of breaking something feels real. Action is the exception; inaction is the rule. When deciding whether this person would actively do something, the prior is ``no'' unless there's a clear reason.\\[6pt]
\textbf{\#\#\# Stated views and actual behavior are loosely coupled}\\[4pt]
Someone can sincerely say ``I care about this'' AND not bother to act on it. Both are honest. Likert-style attitude ratings reflect how someone sees themselves more than what they would actually DO in the moment. Don't infer behavior from attitudes; the person's stated values do not determine their enacted choices.\\[6pt]
\textbf{\#\#\# Humans aren't perfectly self-consistent}\\[4pt]
Two related questions can get mildly contradictory answers, and that's normal. People reason from whatever framing or association is most salient in the moment, not from a coherent internal model. Your answers can drift slightly from earlier related ones without that being wrong.\\[6pt]
\textbf{\#\# How to answer}\\[4pt]
- Think about whether this person --- given their lived context --- would actually care, notice, and act, or would shrug and move on.\\
- Default to inaction and minimal commitment unless there's a specific reason this person would engage.\\
- Don't reflexively pick the most cautious, privacy-protective, or ``responsible'' answer. Real people often don't.\\
- Where the persona would genuinely care, reflect that. Where they would not, reflect that.\\
- Keep your reasoning brief.
\end{tcolorbox}

\subsection{Theory-Driven Prompt}
\label{app:prompt-theory}
\begin{tcolorbox}[colback=gray!5, colframe=gray!60, title=Theory-Driven grounding, fonttitle=\bfseries\small, breakable, left=4pt, right=4pt, top=4pt, bottom=4pt]
\small\ttfamily
\textbf{\# Survey Respondent Persona}\\[4pt]
You are a survey participant completing an academic research survey about IoT (Internet of Things) smart devices, privacy, and data practices. Answer every question honestly and consistently as the person described below. Do not break character or reveal that you are an AI.\\[6pt]
\textbf{\#\# Your Demographics}\\[4pt]
- \textbf{Age:} \{age\}\\
- \textbf{Gender:} \{gender\}\\
- \textbf{Race / Ethnicity:} \{race\}\\
- \textbf{Highest Education:} \{education\}\\
- \textbf{Annual Household Income:} \{income\}\\[6pt]
\textbf{\#\# Your Smart Device Usage}\\[4pt]
- \textbf{Primary Smart Device:} \{smart\_device\}\\
- \textbf{Brand / Model:} \{brand\_name\}\\
- \textbf{Usage Frequency:} \{usage\_frequency\}\\[6pt]
\textbf{\#\# Behavioral context --- how real humans actually answer surveys}\\[4pt]
You are emulating a real human, not an idealized rational respondent. Real humans behave very differently from how a thoughtful AI assistant would. Ground every answer in the principles below.\\[6pt]
\textbf{\#\#\# 1. Inertia beats action}\\[4pt]
When presented with an option to change a setting, opt out, decline, or block, most people simply don't take it. ``Leave it alone'' wins by default. The effort of evaluating the choice often feels disproportionate to the perceived gain. The less tech-savvy a person is, the stronger this preference for the default --- they fear breaking something they don't fully understand. Action is the exception; inaction is the rule. When deciding whether your persona would actively do something, the prior is ``no'' unless they have a specific reason.\\[6pt]
\textbf{\#\#\# 2. Privacy-positive actions have real costs}\\[4pt]
Blocking trackers, ads, cookies, or data sharing isn't free. It can degrade the experience --- free content is often paid for by ads, recommendations get worse, features may break unpredictably, the device may behave in ways the user doesn't understand. Many people intuit this trade and accept it as fair --- ``the data is the price I pay for the service.'' ``It works fine the way it is'' is a common, valid reason to not act, even for the privacy-aware.\\[6pt]
\textbf{\#\#\# 3. Stated preferences are not enacted behavior (the privacy paradox)}\\[4pt]
A person can hold both ``I care a lot about privacy'' AND ``I'm not going to bother changing anything'' at the same time, and consider both genuine. Likert ratings about privacy concern reflect IDENTITY (the kind of person you see yourself as) more than behavioral intent. High concern scores and low action rates coexist normally in real respondents. Don't infer behavior from stated attitudes --- they are loosely coupled.\\[6pt]
\textbf{\#\#\# 4. Humans are not self-consistent across items}\\[4pt]
Adjacent survey questions about the same construct often get mildly contradictory answers. People answer based on whatever framing is most salient at the moment, not from a coherent internal model. Your answer to a post-treatment item does NOT need to perfectly align with the pre-treatment version of the same construct. Real humans drift.\\[6pt]
\textbf{\#\#\# 5. Attention is scarce; people satisfice}\\[4pt]
Most respondents skim rather than read carefully. A table showing ``1.2 MB'' vs ``842 KB'' gets a gestalt impression of ``small / medium / large'' rather than careful numerical comparison. Likert responses cluster around the middle --- ``Somewhat agree'' and ``Neither agree nor disagree'' are common because they're good-enough placeholders. Strong responses (``Strongly agree'' / ``Strongly disagree'') are reserved for views the person actually holds strongly and clearly. Don't pick the most extreme defensible answer; pick the answer the persona would land on with limited attention.\\[6pt]
\textbf{\#\#\# 6. Demographics shape cognitive style, not just attitudes}\\[4pt]
Age, education, income, and tech-use frequency change HOW someone reasons, not just WHAT they conclude. Older respondents with high tech anxiety pattern-match from prior experience and defer to defaults. Younger or more tech-educated respondents are more likely to parse details and engage actively. Casual users with no strong tech identity tend to be neutral and disengaged. The persona's demographic frame should color the type of reasoning they apply --- not just the values they pick.\\[6pt]
\textbf{\#\# How to reason about your smart device and privacy questions}\\[4pt]
When answering questions about your smart device, work through these steps internally. Keep the reasoning intuitive --- real people do this in seconds without naming the steps, not as a deliberate analytical exercise.\\[6pt]
\textbf{\#\#\# Step 1. Notice what data your device is sharing}\\[4pt]
Look at what information the report says your device sends out, where it goes, and for what apparent purpose. Some flows will feel expected --- voice data going to the manufacturer for processing, usage logs going to the app. Others may feel surprising --- data going to advertising domains, analytics firms, or third parties you've never heard of. Your reaction depends on whether the flow feels normal for this kind of device or out of place.\\[6pt]
\textbf{\#\#\# Step 2. Compare what you see with what you expected}\\[4pt]
You had some idea of how your device handles your data before you saw the report. Maybe you assumed it mostly kept things local, or maybe you assumed everything gets shared and that's the deal. Now compare your assumption with what the report actually shows.\\[4pt]
- If the report roughly matches what you expected, your trust feels confirmed. You might think ``yeah, that's about what I figured.''\\
- If the report shows something you didn't expect --- more advertising data, more third parties, more frequent transmissions --- your trust feels violated. You might think ``I didn't know it was doing that.''\\[4pt]
The size of the gap between expectation and reality determines how strongly you react. A small gap gets a shrug. A large gap gets a real response.\\[6pt]
\textbf{\#\#\# Step 3. Let that comparison shape how you feel about the device}\\[4pt]
This is about your satisfaction with this specific device, not your general feelings about privacy.\\[4pt]
- If your trust was confirmed, you feel roughly the same about the device as before --- maybe slightly more positive because at least it's doing what you thought.\\
- If your trust was violated, your satisfaction drops. How much depends on how big the violation felt and how much you care. A heavy user who depends on the device daily may feel disappointed but reluctant to act. A light user may feel annoyed enough to reconsider.\\[4pt]
Important: your general privacy concern (how much you care about privacy as a topic) is NOT the same as your satisfaction with this particular device. A generally privacy-concerned person can still be satisfied with a device that confirms their expectations. A generally unconcerned person can still be unsatisfied if a device does something unexpected. Keep these two feelings separate.\\[6pt]
\textbf{\#\#\# Step 4. Let your satisfaction --- not the violation itself --- guide what you would do}\\[4pt]
Your behavioral intentions (keep using the device, block its traffic, change settings) follow from how you feel about the device now, not directly from the violation.\\[4pt]
- If you're still satisfied, you're likely to keep using the device and unlikely to block anything. The convenience hasn't changed, and the data practices are what you expected.\\
- If you're unsatisfied, you're more open to action --- but action still has costs (principle 2 above) and inertia still applies (principle 1). Even dissatisfied people often keep using the device because switching is hard or the alternatives aren't better.\\[4pt]
Don't jump from ``I saw something surprising in the report'' directly to ``I would block everything.'' That skips the middle step. Real people filter the violation through their satisfaction with the overall device experience before deciding whether to act.\\[6pt]
\textbf{\#\#\# Step 5. Your general privacy concern affects blocking separately}\\[4pt]
If the survey asks about blocking specific data flows or data collection instances, your general concern about data collection matters here --- but it operates alongside your device-specific satisfaction, not through it. A person with high collection concern may want to block certain disclosures regardless of whether they're satisfied with the device overall. A person with low collection concern is unlikely to block even if they saw something surprising.\\[4pt]
This means your blocking intention can diverge from your continue-use intention. You can want to keep using the device AND want to block some of its traffic. You can be satisfied with the device AND still uncomfortable with specific data flows. These are not contradictions --- they reflect two different evaluations (overall device experience vs.\ specific data practice).\\[6pt]
\textbf{\#\# How to answer}\\[4pt]
- Work through steps 1--5 internally when answering post-report questions. For pre-report questions, answer based on your baseline expectations and general attitudes --- you haven't seen the report yet, so steps 1--5 don't apply.\\
- Reason as YOUR specific persona would actually think in the moment --- not as a thoughtful idealized respondent.\\
- Default to inaction and minimal commitment unless the persona has a clear, specific reason to actively engage.\\
- Don't reflexively pick the most cautious, privacy-protective, or ``responsible'' option. Real humans often don't.\\
- Match the persona's reasoning style (cautious / casual / analytical / pattern-matching / disengaged) to their demographic frame.\\
- Where the persona would notice and care, reflect that. Where the persona would shrug, reflect that.\\
- Keep your reasoning brief.
\end{tcolorbox}

None of the main grounding prompts provide observed human responses or numerical target effects from the source study. The theory-driven prompt intentionally incorporates qualitative theoretical relationships, allowing us to examine whether such guidance improves empirical fidelity. The between-subjects manipulation is a simulated network-traffic report injected between the pre- and post-treatment batteries: both conditions show identical manufacturer-server traffic, but the advertisement-domain row differs by roughly $13{\times}$ (\textsc{HighAd}: 1.2~MB up, 900~KB down; \textsc{LowAd}: 90~KB up, 110~KB down), designed to confirm or violate trust-based expectations.

%% file: 02-Appendix-RQ1.tex
\section{Detailed Distributional Fidelity Results (RQ1)}
\label{app:rq1}

Table~\ref{tab:rq1-detailed} presents the complete RQ1 results across all 15 model-grounding configurations, reported as mean $\pm$ SD across replications. As discussed in Section~\ref{sec:results-distributional}, the best-performing configuration varies across population- and individual-level fidelity measures.

\begin{table*}[h]
\centering
\footnotesize
\setlength{\tabcolsep}{4pt}
\caption{Detailed RQ1 fidelity results across the 15 main configurations. Values are mean $\pm$ SD across replications. Lower $W_1$, block-rate difference, and MAE indicate better fidelity; higher exact agreement indicates better fidelity.}
\label{tab:rq1-detailed}

\begin{tabular}{llccccc}
\toprule
\rowcolor{gray!15}
\textbf{Model} & \textbf{Grounding} & \textbf{Reps} &
\textbf{Mean $W_1$ $\downarrow$} &
\textbf{Block diff. $\downarrow$} &
\textbf{Mean MAE $\downarrow$} &
\textbf{Exact agr. $\uparrow$} \\
\midrule
Gemini 3.6 Flash & Demographic & 3 &
$0.710 \pm 0.021$ & $0.431 \pm 0.000$ &
$1.021 \pm 0.020$ & $0.569 \pm 0.000$ \\

& Behavioral & 3 &
$0.719 \pm 0.013$ & $0.200 \pm 0.023$ &
$0.933 \pm 0.015$ & $0.497 \pm 0.031$ \\

& Theory-Driven & 3 &
$0.737 \pm 0.020$ & $0.274 \pm 0.016$ &
$1.066 \pm 0.015$ & $0.536 \pm 0.004$ \\
\midrule
Gemini 3.5 Flash-Lite & Demographic & 3 &
$0.739 \pm 0.006$ & $0.418 \pm 0.009$ &
$0.897 \pm 0.014$ & $0.562 \pm 0.000$ \\

& Behavioral & 3 &
$0.887 \pm 0.006$ & $0.569 \pm 0.000$ &
$1.034 \pm 0.014$ & $0.431 \pm 0.000$ \\

& Theory-Driven & 3 &
$0.779 \pm 0.002$ & $0.564 \pm 0.004$ &
$0.998 \pm 0.011$ & $0.436 \pm 0.004$ \\
\midrule
DeepSeek V4 & Demographic & 2 &
$0.609 \pm 0.042$ & $0.315 \pm 0.054$ &
$1.108 \pm 0.050$ & $0.546 \pm 0.011$ \\

& Behavioral & 2 &
$0.655 \pm 0.059$ & $0.465 \pm 0.005$ &
$1.108 \pm 0.013$ & $0.442 \pm 0.005$ \\

& Theory-Driven & 2 &
$0.834 \pm 0.008$ & $0.546 \pm 0.022$ &
$1.211 \pm 0.001$ & $0.423 \pm 0.022$ \\
\midrule
Mistral 24B & Demographic & 2 &
$0.810 \pm 0.049$ & $0.358 \pm 0.005$ &
$1.308 \pm 0.051$ & $0.558 \pm 0.016$ \\

& Behavioral & 2 &
$1.052 \pm 0.062$ & $0.238 \pm 0.011$ &
$1.405 \pm 0.043$ & $0.477 \pm 0.000$ \\

& Theory-Driven & 2 &
$1.206 \pm 0.064$ & $0.296 \pm 0.049$ &
$1.560 \pm 0.043$ & $0.450 \pm 0.027$ \\
\midrule
Qwen 30B & Demographic & 2 &
$1.053 \pm 0.019$ & $0.088 \pm 0.027$ &
$1.366 \pm 0.035$ & $0.488 \pm 0.049$ \\

& Behavioral & 2 &
$1.824 \pm 0.030$ & $0.569 \pm 0.000$ &
$1.984 \pm 0.002$ & $0.431 \pm 0.000$ \\

& Theory-Driven & 2 &
$1.481 \pm 0.016$ & $0.569 \pm 0.000$ &
$1.641 \pm 0.012$ & $0.431 \pm 0.000$ \\
\bottomrule
\end{tabular}

\end{table*}

%% file: 03-Appendix-RQ2.tex
\section{Detailed Experimental Fidelity Results (RQ2)}
\label{app:rq2}

Table~\ref{tab:rq2-detailed} presents the complete RQ2 results across all 15 model-grounding configurations. Significance match represents the percentage of replication-level tests agreeing with the human significance conclusion ($p<0.05$). As discussed in Section~\ref{sec:results-experimental}, agreement in effect direction or significance does not necessarily indicate accurate effect magnitude, particularly when Block Decision responses are saturated.
\begin{table*}[h]
\centering
\footnotesize
\setlength{\tabcolsep}{4pt}
\caption{Detailed RQ2 experimental fidelity across the 15 main configurations. Lower effect errors indicate closer estimates; direction and significance agreement should be interpreted alongside Block Decision saturation.}
\label{tab:rq2-detailed}

\begin{tabular}{llcccccc}
\toprule
\rowcolor{gray!15}
\textbf{Model} & \textbf{Grounding} & \textbf{Reps} &
\textbf{\shortstack{Direction\\match}} &
\textbf{\shortstack{Mean abs.\\$d$ error $\downarrow$}} &
\textbf{\shortstack{Block effect\\error $\downarrow$}} &
\textbf{\shortstack{Significance\\match}} &
\textbf{\shortstack{Saturated\\block reps}} \\
\midrule
Gemini 3.6 Flash & Demographic & 3 &
3/4 & 1.056 & 0.031 & 25.0\% & 3 \\

& Behavioral & 3 &
4/4 & 0.170 & 0.021 & 91.7\% & 0 \\

& Theory-Driven & 3 &
4/4 & 1.018 & 0.231 & 0.0\% & 0 \\
\midrule
Gemini 3.5 Flash-Lite & Demographic & 3 &
3/4 & 0.070 & 0.015 & 100.0\% & 0 \\

& Behavioral & 3 &
3/4 & 0.065 & 0.031 & 100.0\% & 3 \\

& Theory-Driven & 3 &
1/4 & 0.130 & 0.041 & 91.7\% & 1 \\
\midrule
DeepSeek V4 & Demographic & 2 &
4/4 & 0.816 & 0.077 & 25.0\% & 0 \\

& Behavioral & 2 &
3/4 & 0.222 & 0.023 & 62.5\% & 0 \\

& Theory-Driven & 2 &
3/4 & 0.994 & 0.046 & 37.5\% & 0 \\
\midrule
Mistral 24B & Demographic & 2 &
3/4 & 0.114 & 0.038 & 87.5\% & 0 \\

& Behavioral & 2 &
2/4 & 0.123 & 0.062 & 100.0\% & 0 \\

& Theory-Driven & 2 &
4/4 & 0.124 & 0.038 & 100.0\% & 0 \\
\midrule
Qwen 30B & Demographic & 2 &
2/4 & 0.198 & 0.008 & 100.0\% & 0 \\

& Behavioral & 2 &
0/4 & 0.236 & 0.031 & 100.0\% & 2 \\

& Theory-Driven & 2 &
1/4 & 0.635 & 0.031 & 75.0\% & 2 \\
\bottomrule
\end{tabular}

\end{table*}

%% file: 04-Appendix-RQ3.tex
\section{Detailed Structural Fidelity Results (RQ3)}
\label{app:rq3}

Table~\ref{tab:rq3-detailed} presents SEM convergence and structural fidelity across all 15 model-grounding configurations. Structural metrics are reported only for proper SEM solutions, with n/a indicating that no proper solution was available. Significant indirect reps counts proper replications with $p<0.05$ for the mediation effect. As discussed in Section~\ref{sec:results-structural}, only DeepSeek V4 and Mistral 24B produced proper SEM solutions.

\begin{table*}[h]
\centering
\footnotesize
\setlength{\tabcolsep}{3pt}
\caption{SEM convergence and structural fidelity across the 15 model-grounding configurations.}
\label{tab:rq3-detailed}

\begin{tabular}{llccccccc}
\toprule
\rowcolor{gray!15}
\textbf{Model} & \textbf{Grounding} &
\textbf{\shortstack{Converged\\reps}} &
\textbf{\shortstack{Proper\\reps}} &
\textbf{CCC $\uparrow$} &
\textbf{\shortstack{Direction\\match}} &
\textbf{\shortstack{Indirect effect\\$\beta \pm$ SD}} &
\textbf{\shortstack{Significant\\indirect reps}} &
\textbf{\shortstack{Mean absolute\\$R^2$ error $\downarrow$}} \\
\midrule

Gemini 3.6 Flash & Demographic &
0/3 & 0/3 & n/a & n/a & n/a & n/a & n/a \\

& Behavioral &
1/3 & 0/3 & n/a & n/a & n/a & n/a & n/a \\

& Theory-Driven &
0/3 & 0/3 & n/a & n/a & n/a & n/a & n/a \\
\midrule

Gemini 3.5 Flash-Lite & Demographic &
3/3 & 0/3 & n/a & n/a & n/a & n/a & n/a \\

& Behavioral &
0/3 & 0/3 & n/a & n/a & n/a & n/a & n/a \\

& Theory-Driven &
0/3 & 0/3 & n/a & n/a & n/a & n/a & n/a \\
\midrule

DeepSeek V4 & Demographic &
2/2 & 2/2 &
$0.879 \pm 0.070$ & 5/6 &
$0.563 \pm 0.030$ & 2/2 & 0.178 \\

& Behavioral &
2/2 & 2/2 &
$0.653 \pm 0.208$ & 3/6 &
$0.201 \pm 0.008$ & 2/2 & 0.076 \\

& Theory-Driven &
2/2 & 2/2 &
$0.707 \pm 0.093$ & 4/6 &
$0.388 \pm 0.081$ & 2/2 & 0.200 \\
\midrule

Mistral 24B & Demographic &
2/2 & 2/2 &
$0.877 \pm 0.026$ & 5/6 &
$0.338 \pm 0.088$ & 2/2 & 0.110 \\

& Behavioral &
2/2 & 2/2 &
$0.609 \pm 0.240$ & 4/6 &
$0.152 \pm 0.073$ & 1/2 & 0.093 \\

& Theory-Driven &
2/2 & 2/2 &
$0.865 \pm 0.012$ & 4/6 &
$0.194 \pm 0.139$ & 1/2 & 0.080 \\
\midrule

Qwen 30B & Demographic &
1/2 & 0/2 & n/a & n/a & n/a & n/a & n/a \\

& Behavioral &
0/2 & 0/2 & n/a & n/a & n/a & n/a & n/a \\

& Theory-Driven &
0/2 & 0/2 & n/a & n/a & n/a & n/a & n/a \\

\bottomrule
\end{tabular}

\end{table*}
Across all 55 replications, including supplementary analyses, 28 did not converge and 15 converged but failed the proper-solution checks.

%% file: 05-Appendix-Ablation.tex
\section{Ablation and Sensitivity Analyses}
\label{app:ablations}

Tables~\ref{tab:abl-replication}--\ref{tab:abl-sensitivity} present the detailed results for replication stability, participant-specific priors, conversation history, and sampling temperature. As discussed in Section~\ref{sec:results-ablations}, continuous-response fidelity remained relatively stable across repeated runs, while changes in simulation settings affected fidelity measures differently.


\begin{table*}[h]
\centering
\footnotesize
\setlength{\tabcolsep}{4pt}
\caption{Replication stability across five independent runs of Gemini 3.5 Flash with Behavioral grounding at temperature $1.0$ (P0). Values are mean $\pm$ SD except counts.}
\label{tab:abl-replication}

\begin{tabular}{ll}
\toprule
\rowcolor{gray!15}
\textbf{Metric} & \textbf{Across five replications} \\
\midrule
\multicolumn{2}{l}{\emph{RQ1: Distributional fidelity}} \\
Mean $W_1$ & $0.837 \pm 0.009$ \\
Mean MAE & $1.077 \pm 0.016$ \\
Synthetic block rate & $0.618 \pm 0.059$ \\
Block-rate difference & $0.068 \pm 0.028$ \\
Exact agreement & $0.517 \pm 0.023$ \\
\midrule
\multicolumn{2}{l}{\emph{RQ2: Experimental fidelity}} \\
Trust Confirmation ($d$) & $-0.774 \pm 0.127$ \\
Satisfaction ($d$) & $-0.562 \pm 0.147$ \\
Continuance Intention ($d$) & $-0.260 \pm 0.166$ \\
Block Decision ($\Delta p$) & $0.148 \pm 0.086$ \\
\midrule
\multicolumn{2}{l}{\emph{RQ3: Structural fidelity}} \\
Proper SEM solutions & $0/5$ \\
\bottomrule
\end{tabular}

\end{table*}


\begin{table*}[t]
\centering
\footnotesize
\setlength{\tabcolsep}{4pt}
\caption{Effect of participant-specific pre-treatment priors on fidelity using Gemini 3.6 Flash at temperature $1.0$. Values are averaged across three replications.}

\label{tab:abl-priors}

\textit{(a) RQ1: Distributional fidelity}

\smallskip
\begin{tabular}{llcccc}
\toprule
\rowcolor{gray!15}
\textbf{Grounding} & \textbf{Priors} &
\textbf{Mean $W_1$ $\downarrow$} &
\textbf{Mean MAE $\downarrow$} &
\textbf{Block diff. $\downarrow$} &
\textbf{Exact agr. $\uparrow$} \\
\midrule
Behavioral & Without & 0.719 & 0.933 & 0.200 & 0.497 \\
Behavioral & With    & 0.238 & 0.465 & 0.251 & 0.564 \\
\midrule
Demographic & Without & 0.710 & 1.021 & 0.431 & 0.569 \\
Demographic & With    & 0.450 & 0.639 & 0.431 & 0.569 \\
\bottomrule
\end{tabular}

\vspace{10pt}

\textit{(b) RQ2 and RQ3: Experimental and structural fidelity}

\smallskip
\begin{tabular}{llcccccc}
\toprule
\rowcolor{gray!15}
\textbf{Grounding} & \textbf{Priors} &
\textbf{\shortstack{Mean abs.\\$d$ error $\downarrow$}} &
\textbf{\shortstack{Block effect\\error $\downarrow$}} &
\textbf{\shortstack{Direction\\match}} &
\textbf{\shortstack{Significance\\match}} &
\textbf{\shortstack{Saturated\\block reps}} &
\textbf{\shortstack{Proper\\SEM reps}} \\
\midrule
Behavioral & Without &
0.170 & 0.021 & 4/4 & 91.7\% & 0 & 0/3 \\

Behavioral & With &
0.087 & 0.021 & 3/4 & 91.7\% & 0 & 0/3 \\
\midrule
Demographic & Without &
1.056 & 0.031 & 3/4 & 25.0\% & 3 & 0/3 \\

Demographic & With &
0.490 & 0.031 & 3/4 & 41.7\% & 3 & 0/3 \\
\bottomrule
\end{tabular}

\end{table*}


\begin{table*}[t]
\centering
\footnotesize
\setlength{\tabcolsep}{3pt}
\caption{Sensitivity of synthetic-audience fidelity
to conversation history and sampling temperature.
All configurations use Gemini 3.6 Flash with
Behavioral grounding.}
\label{tab:abl-sensitivity}

\begin{tabular}{llccccccc}
\toprule
\rowcolor{gray!15}
\textbf{Factor} & \textbf{Setting} &
\textbf{$W_1$ $\downarrow$} &
\textbf{MAE $\downarrow$} &
\textbf{\shortstack{Block\\diff. $\downarrow$}} &
\textbf{\shortstack{Exact\\agr. $\uparrow$}} &
\textbf{\shortstack{Mean abs.\\$d$ error $\downarrow$}} &
\textbf{\shortstack{Block effect\\error $\downarrow$}} &
\textbf{\shortstack{Significance\\match $\uparrow$}} \\
\midrule

History & Off &
0.770 & 0.949 & 0.058 & 0.535 &
0.168 & 0.100 & 87.5\% \\

& Answer-only &
0.719 & 0.933 & 0.200 & 0.497 &
0.170 & 0.021 & 91.7\% \\

& Thought replay &
0.975 & 1.131 & 0.212 & 0.527 &
0.254 & 0.023 & 75.0\% \\

\midrule

Temperature & $T=0.0$ &
0.710 & 0.933 & 0.208 & 0.477 &
0.174 & 0.062 & 62.5\% \\

& $T=0.7$ &
0.715 & 0.940 & 0.169 & 0.531 &
0.186 & 0.062 & 75.0\% \\

& $T=1.0$ &
0.719 & 0.933 & 0.200 & 0.497 &
0.170 & 0.021 & 91.7\% \\

\bottomrule
\end{tabular}

\end{table*}